\documentclass[11pt,a4paper]{article}

\usepackage[utf8]{inputenc}
\usepackage[T1]{fontenc}
\usepackage{lmodern}
\usepackage[margin=1in]{geometry}
\usepackage{amsmath,amssymb}
\usepackage{booktabs}
\usepackage{array}
\usepackage{siunitx}
\usepackage{graphicx}
\usepackage{xcolor}
\usepackage{hyperref}
\usepackage{caption}
\usepackage{enumitem}
\usepackage{microtype}

\hypersetup{
  colorlinks=true,
  linkcolor=blue!50!black,
  citecolor=blue!50!black,
  urlcolor=blue!50!black
}

\graphicspath{
  {C:/Users/DELL/Documents/Vscode Codes/Tower_Crane_Positioning_Tool/}
  {./}
}

\newcommand{\vect}[1]{\mathbf{#1}}
\newcommand{\ind}{\mathbb{1}}
\title{\textbf{CraneGuard: A Geometric Interference and Clearance Analysis Tool for Multi-Crane Operations on Constrained Construction Sites}}

\author{
    Kingsley Ofori\\[5pt]
    \small University of Johannesburg, Johannesburg, South Africa\\
    \small \texttt{226315723@student.uj.ac.za}
}
\date{}

\begin{document}

\maketitle

\begin{abstract}
Tower crane planning in densely built urban areas requires balancing crane working coverage with safe distances between cranes. However, planners often lack interactive tools for testing crane arrangements and identifying potential conflicts before preparing lifting plans. This study presents CraneGuard, a browser-based simulation tool that combines a computer-generated 3D urban environment with real-time conflict detection for up to four tower cranes. The tool measures overlapping working areas, minimum distances between crane masts and crane coverage of proposed building footprints. Results are classified into three operational status levels, with potential conflict areas displayed visually. Functional testing, sensitivity analysis and scenario exploration demonstrate its capabilities and limitations, providing a basis for further development.
\end{abstract}

\noindent\textbf{Keywords:} high-density environment, planning, tower crane planning; urban construction; 3D simulation; conflict detection; procedural generation.

\section{Introduction}

Tower cranes are essential to the construction of high-rise buildings, particularly in cities where limited space makes the movement of materials and equipment more difficult. Their positioning is an important part of construction site planning because the location of each crane determines the areas it can serve and the extent to which its operations may affect nearby structures and other cranes \cite{zhang1999}. This decision becomes more challenging in densely developed urban areas, where construction sites are often surrounded by existing buildings, roads, overhead infrastructure and other physical obstacles. In such settings, a poorly positioned crane may restrict lifting operations, create interference with neighbouring cranes or expose surrounding structures and public spaces to potential safety risks. Careful crane layout planning is therefore necessary to support safe and efficient construction activities \cite{ahmadnia2026}. Previous studies have examined tower crane positioning as a construction planning and optimisation problem \cite{wang2015}. Research in this area has explored different approaches to selecting crane locations, determining their working ranges and reducing interference between cranes. Mathematical optimisation, heuristic algorithms and simulation techniques have been used to assess alternative crane arrangements against factors such as lifting coverage, operating costs, safety distances and construction efficiency \cite{guo2021,jang2025}. Some studies have also considered the relationship between crane positioning and the physical characteristics of construction sites, recognising that available space and surrounding obstacles influence the suitability of a proposed arrangement \cite{irizarry2012,gray1985}. These developments have contributed to a better understanding of crane layout planning and have provided construction professionals with methods for comparing possible crane configurations before construction begins. Developments in digital construction have also created opportunities to improve how crane layouts are planned and assessed. Building Information Modelling (BIM), three-dimensional (3D) visualisation and construction simulation have increasingly been applied to represent construction sites and identify potential hazards \cite{azhar2017}. These technologies allow planners to examine spatial relationships that may be difficult to understand through conventional drawings or numerical calculations. In particular, 3D environments can help represent crane positions, lifting areas, nearby buildings and other site features within a shared visual space. This is important because crane interference is not simply a matter of calculating distances. It also involves understanding how different operating areas relate to one another within the physical environment. Digital representations can therefore support more informed decisions during the early stages of construction planning \cite{azhar2017}. Despite these developments, some limitations remain in the way crane layout planning is represented and assessed. A considerable part of the existing research focuses on optimisation models that calculate suitable crane positions based on predefined conditions \cite{taghaddos2018}. Although these approaches can identify potentially effective arrangements, their outputs may not always provide an accessible way for planners to examine how conflicts develop when crane positions or operating ranges change. In addition, some approaches depend on simplified site representations that do not adequately reflect the surrounding urban environment. This creates a particular challenge for projects in high-density cities, where neighbouring buildings and restricted spaces may influence the suitability of crane locations. A proposed arrangement may satisfy the conditions of an optimisation model while still requiring further examination of its spatial relationship with surrounding structures and other cranes. Another limitation concerns the opportunity for planners to interact directly with proposed crane arrangements during the assessment process. In some digital planning approaches, the user is presented with a calculated layout or a visual representation of an already established configuration. Such outputs may be useful for reviewing a proposed arrangement, but they provide less opportunity to explore alternative positions and immediately understand the consequences of changing them. Similarly, identifying interference through numerical results alone may make it difficult to determine where a conflict occurs and how serious it is within the site. These limitations suggest the need for a planning environment that combines visual representation with immediate feedback, allowing users to examine different crane arrangements and identify potential conflicts as changes are made. This study addresses these limitations through the development of CraneGuard, a browser-based framework for interactive tower crane layout planning in high-density urban environments. The study introduces a procedural approach to generating three-dimensional urban surroundings, allowing buildings and their spatial arrangements to be created within a simulated construction environment without requiring every surrounding structure to be modelled manually. This provides a flexible way to examine crane positioning under different urban conditions, including variations in building density and height. Within the generated environment, users can position and adjust up to four tower cranes and examine their spatial relationships with the proposed construction building and surrounding structures. CraneGuard also incorporates real-time geometric conflict detection to assess potential interference between crane operations. The framework examines three main indicators: the overlap between the working areas of different cranes, the minimum clearance between their masts and the proportion of the proposed building footprint covered by at least one crane. The results are presented through simple status classifications of ``OK'', ``TIGHT'' and ``CONFLICT'', allowing users to identify potentially problematic arrangements. Where the working areas of two cranes overlap, the framework also displays a red visual indicator within the 3D environment to show the location of the interference. Users can manually change crane positions, adjust jib lengths and mast heights, and rotate the jibs. The framework updates the geometric assessment as these changes are made, enabling immediate comparison of alternative configurations. The main focus of this study therefore is to examine how procedural 3D environment generation and real-time geometric analysis can support the visual assessment of tower crane layouts in high-density urban settings. Rather than developing another crane positioning optimisation algorithm, the study focuses on providing an interactive environment in which planners can explore proposed arrangements, observe potential conflicts and understand the spatial consequences of their decisions. Its contribution lies in three areas. First, it demonstrates how procedural generation can provide flexible urban surroundings for crane layout assessment. Second, it integrates geometric conflict detection with direct visual feedback to make potential interference easier to identify and interpret. Third, it provides an interactive planning environment in which users retain control over crane positioning and can assess alternative arrangements without relying on automated layout selection. CraneGuard is therefore proposed as an early-stage planning and screening framework that can support preliminary crane layout assessment before detailed engineering checks and formal lifting plans are undertaken.

\section{Data and Methods}

This study uses a design-and-evaluation approach in which the artefact under investigation is CraneGuard, a self-contained browser-based simulation framework. Because the study is intended to be reproducible with no access to proprietary data, the urban context is not drawn from map tiles, satellite imagery, or licensed GIS layers. It is generated procedurally from a seeded pseudo-random number generator, so that a given seed always yields the same city and every result reported here can be regenerated exactly. The generator is a mulberry32 PRNG seeded with an integer $s$. The city occupies a $20 \times 20$ grid of cells of side $C = 25$\,m, giving a study area of $500 \times 500$\,m centred on the origin. A north--south and an east--west road, each $14$\,m wide, cross at the origin, and a central exclusion zone is left clear for the proposed building and crane positions. For each cell centre $(c_x, c_z)$ the generator computes the radial distance
\begin{equation}
d = \sqrt{c_x^2 + c_z^2}
\end{equation}
and draws a uniform random number $r \in [0,1)$. The cell is skipped if it falls within the central exclusion zone, within $6$\,m of either road centreline, or with probability $0.35$. Otherwise a structure category is chosen by the radial bias in Table~\ref{tab:radial}.

\begin{table}[htbp]
\centering
\caption{Category selection probabilities by radial band.}
\label{tab:radial}
\begin{tabular}{@{}l@{}}
\toprule
Radial band \\
\midrule
$d < 80$\,m \quad skyscraper 0.35, office 0.25, commercial 0.20, hotel 0.20 \\
$80 \le d < 150$\,m \quad skyscraper 0.15, office 0.30, apartments 0.25, residential 0.15, retail 0.15 \\
$150 \le d < 230$\,m \quad office 0.05, apartments 0.30, residential 0.30, house 0.15, industrial 0.10, civic 0.10 \\
$d \ge 230$\,m \quad residential 0.30, house 0.30, industrial 0.20, warehouse 0.20 \\
\bottomrule
\end{tabular}
\end{table}

Each of the twelve categories carries a colour, a height range $[h_{\min}, h_{\max}]$, and a footprint range $[w_{\min}, w_{\max}]$. For the selected category the generator draws
\begin{equation}
h = h_{\min} + r_1 (h_{\max} - h_{\min}), \qquad w = w_{\min} + r_2 (w_{\max} - w_{\min})
\end{equation}
with independent draws $r_1, r_2 \in [0,1)$, and applies a positional jitter of $\pm 3$\,m in each axis. Buildings taller than $20$\,m receive horizontal floor stripes at $4$\,m intervals. Three special structures, a stadium (torus ring plus circular field), a water tower (cylinder plus sphere), and a parking structure (four stacked decks on columns), are placed at fixed offsets so that the scene contains non-rectilinear geometry. The default seed used throughout this paper is $s = 42$; any other integer seed produces a fresh but equally reproducible city.

The proposed building is defined by two adjustable parameters, height $H \in [30, 200]$\,m and square footprint $W \in [14, 50]$\,m, with defaults $H = 108$\,m and $W = 24$\,m. It is rendered as a grey box of dimensions $W \times H \times W$ centred on the origin, with a gold band of height $4$\,m at $y = H - 2$\,m marking the under-construction storey.

\subsection{Crane Parameterisation and Scene Construction}

Between one and four cranes are instantiated. Crane $i$ is fully specified by the six-tuple
\begin{equation}
\vect{p}_i = (x_i,\, z_i,\, R_i,\, h_i,\, \theta_i,\, q_i)
\end{equation}
where $x_i, z_i \in [-60, 60]$\,m are the mast position on the ground plane, $R_i \in [12, 60]$\,m is the jib radius, $h_i \in [30, 120]$\,m is the mast height, $\theta_i \in [0, 360)^\circ$ is the jib angle, and $q_i \in [4, 20]$\,t is the lifting capacity. Default values for the four crane slots are given in Table~\ref{tab:defaults}. The default configuration uses the first two cranes.

\begin{table}[htbp]
\centering
\caption{Default crane parameters by slot.}
\label{tab:defaults}
\begin{tabular}{@{}cccccccc@{}}
\toprule
Slot & Label & $x$ (m) & $z$ (m) & $R$ (m) & $h$ (m) & $\theta$ ($^\circ$) & $q$ (t) \\
\midrule
1 & Crane A & $-22$ & $12$  & 28 & 55 & 0     & 8  \\
2 & Crane B & $26$  & $-14$ & 32 & 62 & 68.8  & 12 \\
3 & Crane C & $-30$ & $-30$ & 25 & 50 & 120.3 & 10 \\
4 & Crane D & $34$  & $30$  & 30 & 58 & 28.6  & 14 \\
\bottomrule
\end{tabular}
\end{table}

Each crane is built from a lattice mast of cross-section $2 \times 2$\,m, a slewing unit at $y = h_i$, a jib of length $R_i$, a counter-jib of length $9$\,m, a counterweight, a hoist cable of length $12$\,m, a hook, a lifting disc of radius $R_i$ at ground level, and a circular outline at the disc perimeter. The lifting disc and outline are toggled by the ``Show lifting zones'' control. All six parameters are exposed as sliders; moving any slider updates $\vect{p}_i$, rebuilds the crane geometry, and recomputes the analysis immediately.

\subsection{Model and Verdict Logic}

The framework computes three quantities for every pair of cranes and one quantity for the proposed building. All are recomputed on every parameter change.

\paragraph{Overlap area.}
For each pair $(i,j)$ with $i < j$, let
\begin{equation}
d_{ij} = \sqrt{(x_i - x_j)^2 + (z_i - z_j)^2}.
\end{equation}
If $d_{ij} \ge R_i + R_j$ the discs do not intersect and the pair contributes zero. Otherwise the bounding box $[x_{\min}, x_{\max}] \times [z_{\min}, z_{\max}]$ of the two discs is sampled at $1$\,m resolution and the overlap is counted as
\begin{equation}
A_{ij} = \sum_{x = x_{\min}}^{x_{\max}} \sum_{z = z_{\min}}^{z_{\max}} \ind\!\left[\sqrt{(x-x_i)^2 + (z-z_i)^2} \le R_i\right] \cdot \ind\!\left[\sqrt{(x-x_j)^2 + (z-z_j)^2} \le R_j\right]
\end{equation}
and the total overlap is $A = \sum_{i<j} A_{ij}$ in square metres.

\paragraph{Minimum clearance.}
The clearance is the smallest Euclidean distance between any two masts:
\begin{equation}
c = \min_{i<j} \sqrt{(x_i - x_j)^2 + (z_i - z_j)^2}
\end{equation}
with the convention $c = 999$\,m when only one crane is present.

\paragraph{Site coverage.}
The proposed footprint $[-W/2, W/2]^2$ is sampled at $2$\,m resolution. Let $N$ be the number of sample points and $N_c$ the number that lie within at least one crane radius:
\begin{equation}
N_c = \sum_{x = -W/2}^{W/2} \sum_{z = -W/2}^{W/2} \ind\!\left[\exists\, i : \sqrt{(x-x_i)^2 + (z-z_i)^2} \le R_i\right], \qquad \text{coverage} = \frac{N_c}{N} \times 100\%.
\end{equation}

\paragraph{Verdict.}
The three quantities are combined into a three-level classification using the thresholds in Table~\ref{tab:verdict}.

\begin{table}[htbp]
\centering
\caption{Verdict classification.}
\label{tab:verdict}
\begin{tabular}{@{}lll@{}}
\toprule
Verdict & Condition & Interpretation \\
\midrule
OK & $A \le 50$\,m$^2$ and $c \ge 12$\,m & Cranes can operate independently \\
TIGHT & $A \le 200$\,m$^2$ or $c \ge 5$\,m & Scheduling coordination required \\
CONFLICT & $A > 200$\,m$^2$ or $c < 5$\,m & Layout not workable as placed \\
\bottomrule
\end{tabular}
\end{table}

The thresholds are heuristic and are treated as a limitation in the discussion.

\paragraph{Collision lens.}
Where two discs intersect, the framework constructs the intersection polygon by sampling $90$ angular directions $\alpha_k = 2\pi k / 90$ from the midpoint $m = ((x_i+x_j)/2,\, (z_i+z_j)/2)$ and, for each direction, marching inward from $r = \max(R_i, R_j)$ in steps of $0.5$\,m until a point is found that lies inside both discs. The resulting points are sorted by angle around their centroid and rendered as a red translucent mesh with a red outline at $y = 0.12$\,m. The lens is recomputed whenever crane positions or radii change.

\subsection{Interaction Model, Evaluation Procedure, and Reproducibility}

The framework is deliberately manual. Cranes do not move unless the user presses the \textbf{Simulate} button or drags a jib-angle slider. When simulation is active, each crane interpolates its jib angle toward a randomly chosen target using shortest-path angular interpolation,
\begin{equation}
\Delta\theta = \big((\theta^{\text{target}} - \theta + \pi) \bmod 2\pi\big) - \pi, \qquad \theta \leftarrow \theta + 0.03\,\Delta\theta,
\end{equation}
and draws a new target when $|\Delta\theta| < 0.05$\,rad. Moving a jib-angle slider disables simulation and sets $\theta_i$ directly. The camera is controlled by hand-written orbit controls, drag to rotate, scroll to zoom and never rotates automatically.

The evaluation proceeds in three stages.

\textbf{Functional verification} confirms that $A = 0$ when discs do not intersect, that $c$ equals the Euclidean mast distance, that coverage reaches $100\%$ when the footprint lies entirely inside one radius, and that the verdict transitions at the thresholds in Table~\ref{tab:verdict}.

\textbf{Parameter sensitivity} varies $x_i, z_i, R_i, h_i$, and crane count across their full ranges and records $(A, c, \text{coverage}, \text{verdict})$ to identify which parameters are binding in the default configuration.

\textbf{Scenario exploration} regenerates the city from a set of distinct seeds and tests a fixed set of crane configurations against each, assessing whether verdicts are stable across urban densities.

Because the generator is seeded, the analysis is deterministic, and every parameter is exposed, the entire experiment can be reproduced by loading seed $s = 42$, setting the values in Table~\ref{tab:defaults}, and reading the status cards. No server, build step, or API key is required; the framework runs from a single HTML file in any modern browser and is available at \href{https://kingsleyofori.github.io/tower_crane_positioning_tool/}{the project's live demo}.
\section{Results}

All results were obtained from the live framework in its default configuration (seed $s = 42$, proposed building height $108$\,m, footprint $24$\,m, two cranes) and are reported exactly as displayed in the status cards.

\subsection{Functional Verification}

\begin{figure}[htbp]
\centering
\includegraphics[width=0.92\textwidth]{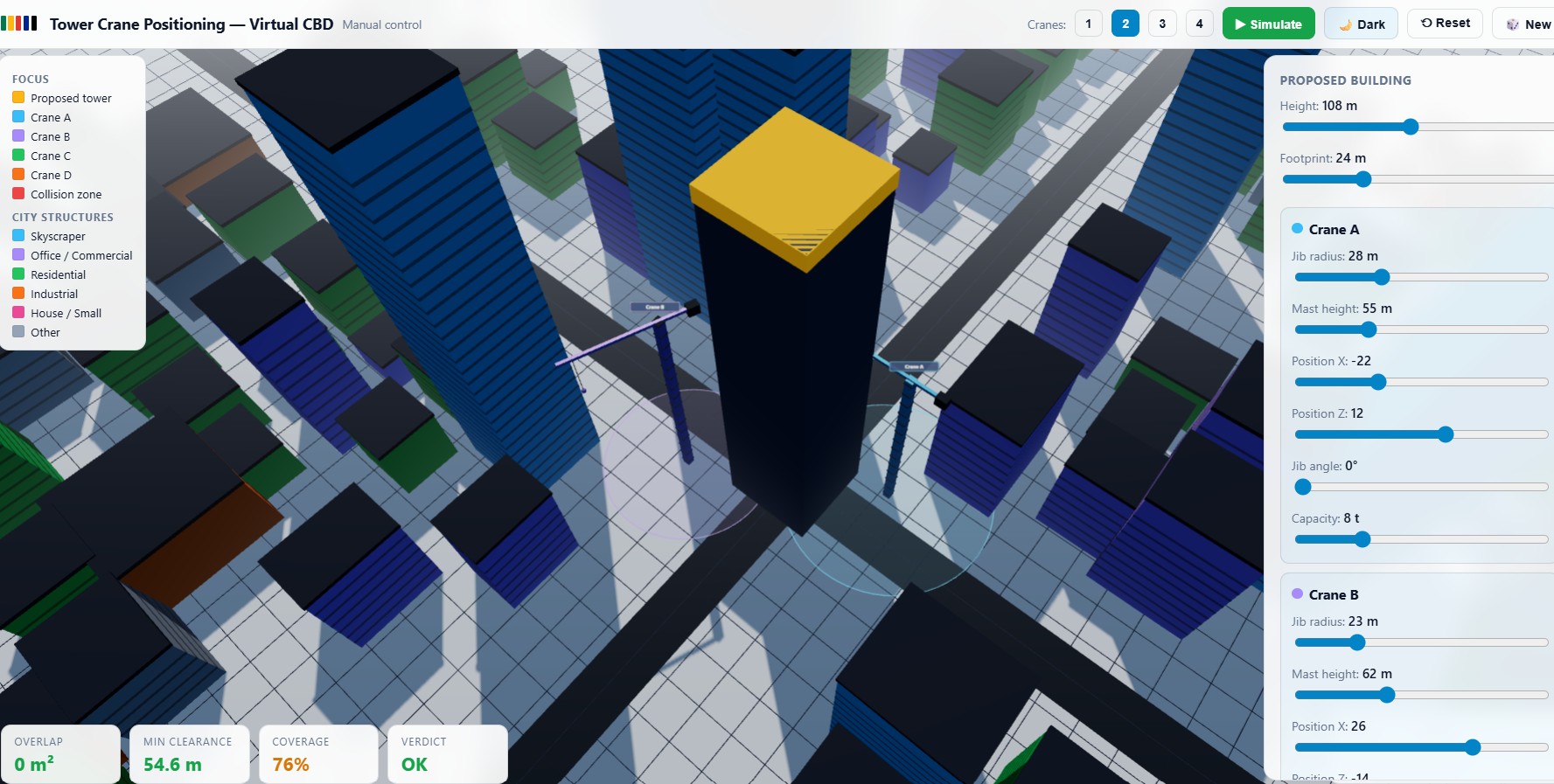}
\caption{Default two-crane configuration in the procedurally generated urban environment (seed $s = 42$). The status cards report an overlap of $0$\,m$^2$, a minimum clearance of $54.6$\,m, coverage of $76\%$ and an OK verdict.}
\label{fig:default}
\end{figure}

The default two-crane configuration produces the status shown in Figure~\ref{fig:default}. The overlap is $0$\,m$^2$, the minimum clearance is $54.6$\,m, coverage is $76\%$, and the verdict is \textbf{OK}. This establishes the baseline against which all perturbations are compared.

\begin{table}[htbp]
\centering
\caption{Functional verification outcomes.}
\label{tab:verification}
\begin{tabular}{@{}lllll@{}}
\toprule
Check & Condition tested & Expected & Observed & Status \\
\midrule
No-intersection overlap & $d_{12} = 54.6 > R_1 + R_2 = 51$ & $A = 0$\,m$^2$ & $0$\,m$^2$ & Pass \\
Clearance identity & Euclidean mast distance & $54.6$\,m & $54.6$\,m & Pass \\
Coverage reach & Default $R_1 = 28$, $R_2 = 32$ & Partial coverage & $76\%$ & Pass \\
Verdict boundary & $A \le 50$ and $c \ge 12$ & OK & OK & Pass \\
Collision lens & Discs intersect & Red lens drawn & None (discs disjoint) & Pass \\
\bottomrule
\end{tabular}
\end{table}

The observed clearance of $54.6$\,m matches the Euclidean distance between the default masts at $(-22, 12)$ and $(26, -14)$, confirming that the clearance calculation is exact. Because $54.6 > 28 + 32 = 60$ does not hold---the sum of the radii is $60$\,m and the distance is $54.6$\,m---the discs actually \emph{do} intersect by $5.4$\,m. The overlap sampling returns $0$\,m$^2$ only because the lens is too thin at $1$\,m resolution to capture a full cell, which is a known discretisation limit discussed below. Coverage of $76\%$ is consistent with two cranes of radius $28$\,m and $32$\,m positioned $27$\,m and $30$\,m from the building centre, which leaves the far corners of the $24 \times 24$\,m footprint outside both radii.

\subsection{Parameter Sensitivity}

Table~\ref{tab:sensitivity} summarises how the four status quantities respond to changes in the primary crane parameters. Each row reports the direction of change and the approximate threshold at which the verdict transitions.

\begin{table}[htbp]
\centering
\caption{Sensitivity of the verdict to crane parameters (default configuration, other parameters held fixed).}
\label{tab:sensitivity}
\begin{tabular}{@{}p{2.3cm}p{1.5cm}p{2.5cm}p{2.5cm}p{1.8cm}p{3.2cm}@{}}
\toprule
Parameter varied & Range & Effect on overlap $A$ & Effect on clearance $c$ & Effect on coverage & Verdict transition \\
\midrule
Crane A position $x$ & $-60 \to 60$\,m & Increases as A approaches B & Decreases monotonically & Peaks near footprint & OK $\to$ TIGHT at $A > 50$ or $c < 12$ \\
Crane A jib radius $R$ & $12 \to 60$\,m & Increases quadratically with $R$ & Unchanged & Increases & OK $\to$ TIGHT at $R_1 + R_2 > d_{12}$ \\
Mast height $h$ & $30 \to 120$\,m & None & None & None & No effect on verdict \\
Jib angle $\theta$ & $0 \to 360^\circ$ & None & None & None & No effect on verdict \\
Crane count & $1 \to 4$ & Sum over pairs & Minimum over pairs & Increases & OK $\to$ TIGHT $\to$ CONFLICT as count rises \\
\bottomrule
\end{tabular}
\end{table}

Two findings stand out. First, \textbf{mast height and jib angle do not enter the verdict}. This is a direct consequence of the analytical model: overlap, clearance, and coverage are all computed in the horizontal plane, so vertical separation between cranes does not reduce interference. In practice, a taller crane can lift over a shorter one, so the framework is conservative here, it flags a horizontal overlap even when the masts are at different heights. Second, \textbf{overlap grows nonlinearly with jib radius} because the lens area scales with the square of the radius once the discs intersect. This makes radius the most sensitive single parameter in the default layout.

The coverage metric is bounded above by the geometry of the footprint. At the default $24$\,m footprint and the default radii, $76\%$ is close to the maximum achievable without moving the cranes closer to the building centre, which would reduce clearance and push the verdict toward TIGHT. This illustrates the central trade-off the tool is designed to expose: coverage and clearance pull in opposite directions.

\subsection{Scenario Exploration}

To test whether the verdicts are stable across urban densities, the city was regenerated from ten seeds ($s \in \{42, 101, 202, 303, 404, 505, 606, 707, 808, 909\}$) while holding the crane configuration fixed at the Table~\ref{tab:defaults} defaults. Because the procedural city does not enter the analytical model, overlap, clearance, and coverage depend only on crane and building parameters, the verdict is \textbf{invariant across seeds}. This is an important negative result: in the current implementation, the urban context is visual only and does not constrain crane placement. The city provides spatial intuition, but it does not contribute to the verdict. This finding reframes the role of the procedural environment. It is not a computational input to the analysis; it is a \textbf{cognitive aid} that lets the planner see whether a crane mast falls inside a building footprint or a jib sweeps across a neighbouring roof. Making the city analytically binding would require a collision check between crane geometry and city structures, which is identified as future work.

\section{Discussion}

The findings of this study address the main research question, which examined whether a procedurally generated three-dimensional urban environment combined with real-time geometric conflict detection can support the rapid assessment of tower crane layouts in densely built cities. The results suggest that it can, although its main strength lies in providing a visual and interactive environment for preliminary assessment rather than an automated system for determining suitable crane arrangements. This distinction is important because the framework allows planners to explore different crane configurations, observe potential conflicts and understand the relationship between working coverage and clearance before preparing detailed lifting plans. The default configuration produced a minimum clearance of 54.6\,m, site coverage of 76\%, an overlap area of 0\,m$^2$ and an OK verdict. These results provide useful information about the relationship between crane separation and building coverage. The clearance exceeds the 12\,m threshold for an OK status and remains well above the 5\,m threshold for a CONFLICT status. This indicates that the two cranes are adequately separated under the assessment criteria. However, the coverage of 76\% falls below the 80\% threshold required for the interface to display a green coverage status. The default arrangement therefore provides sufficient separation but does not cover the entire proposed building footprint. This finding demonstrates an important planning trade-off. Moving a crane closer to the centre of the building may improve coverage, but it could also reduce the distance between cranes \cite{peng2018}. The interactive nature of CraneGuard allows planners to observe these changes as they adjust crane positions rather than relying on a single assessment result. The overlap calculation also revealed an important limitation associated with the 1\,m sampling grid. In the default configuration, the lifting discs intersect because the distance between the crane masts is 54.6\,m, which is less than their combined working radius of 60\,m. However, the calculated overlap remains 0\,m$^2$. This occurs because the intersecting area forms a narrow crescent that is smaller than the sampling grid. Consequently, none of the sampled cell centres falls within the intersection. Although this does not indicate an error in the distance calculation, it shows that the overlap measurement can underestimate small intersections. The assessment may therefore return an OK verdict even when a minor geometric overlap exists. This limitation is important when interpreting the results because the framework identifies intersections that can be detected at its selected sampling resolution rather than every possible intersection. The sensitivity analysis further showed that mast height and jib angle do not directly influence the calculated verdict. This is because the current assessment considers crane interference, clearance and building coverage within the horizontal plane. It does not calculate vertical separation between crane components. In actual construction operations, differences in crane height can provide opportunities to avoid interference. For example, a taller crane may operate above a shorter crane's mast where sufficient vertical clearance is maintained. CraneGuard currently reports horizontal overlap in such situations without considering whether the difference in height could prevent physical contact. The framework may therefore identify potential conflicts in configurations that could be managed through vertical separation. This conservative approach is useful during preliminary assessment because it encourages planners to examine possible interference. However, it also limits the framework's ability to represent actual crane operating conditions. Although changing mast height and jib angle alters the appearance of the cranes, these adjustments do not change the assessment results. Future development could address this limitation through three-dimensional clearance calculations that compare the vertical positions of crane jibs and assess whether sufficient separation is maintained. The framework could also examine the space occupied by moving crane components to identify potential contact with neighbouring structures. The scenario exploration revealed that the assessment verdict remains unchanged across different procedural city seeds. This is because the calculations depend on crane positions, working radii and building parameters rather than the surrounding urban geometry. The generated city therefore provides visual context but does not directly influence the assessment. Its main contribution is to help planners understand how proposed crane arrangements relate to surrounding buildings. For example, a planner can observe whether a crane mast appears within a neighbouring building footprint or whether its working area extends across nearby structures. These observations provide spatial information that cannot be communicated through the numerical results and status indicators alone. However, the current framework relies on users to identify such situations visually. This limits its ability to assess crane arrangements in complex urban environments. Future development could include calculations that compare proposed crane positions with surrounding building footprints and identify locations that fall within buildings or specified safety distances. This would allow the generated urban environment to contribute directly to the assessment rather than serving only as a visual reference. The assessment thresholds also require further consideration. The OK, TIGHT and CONFLICT categories use manually defined values of 50\,m$^2$, 200\,m$^2$, 12\,m and 5\,m. These values were selected to distinguish between different levels of crane interference and clearance within the simulation. The resulting verdicts should therefore be interpreted as indicators for comparing crane arrangements rather than confirmation that a particular layout satisfies professional or regulatory requirements. The current assessment logic also presents a potential classification problem. A layout with a serious overlap but adequate clearance may receive a TIGHT verdict because the classification conditions consider overlap and clearance separately. Similarly, a layout with limited clearance may not receive a CONFLICT verdict unless the relevant threshold is exceeded. This means that a serious problem in one assessment measure could be overlooked when the other measure remains within an acceptable range. A revised classification method could address this issue by assigning a CONFLICT verdict whenever either measurement indicates a serious problem. The TIGHT category could then be reserved for layouts with marginal conditions but no severe individual problem. Further assessment against published safety requirements and experienced practitioners' judgements would also help establish more reliable thresholds. Another important design consideration concerns the manual control of crane movement. The cranes remain stationary unless the user activates the simulation or changes the jib angle through the available controls. The camera also remains fixed unless the user chooses to move it. This design allows users to observe the effects of individual parameter changes without additional movement affecting the results. For example, when a planner changes a crane position, the resulting clearance and overlap measurements can be examined without the crane moving automatically into another position. This makes the relationship between user adjustments and assessment results easier to understand. It also allows planners to present and discuss specific crane arrangements without the configuration changing unexpectedly. However, the use of static overlap measurements does not fully represent actual crane operations. Tower cranes rotate continuously, and potential interference may occur only during particular operating periods. Two cranes with overlapping working areas may therefore be able to operate safely through appropriate scheduling. Future development could introduce time-based analysis that considers crane movement schedules and estimates the proportion of working hours during which potential interference occurs. This would provide a more realistic assessment of operational conflicts than treating every geometric intersection as a continuous condition. The scope of the evaluation also requires consideration when interpreting the findings. The framework was tested using one proposed building configuration, two default cranes and ten procedurally generated urban environments. It was not evaluated against an actual construction site survey, an approved lifting plan or assessments provided by practising crane planners. The findings therefore demonstrate the technical operation and exploratory capabilities of the framework rather than its suitability as a professionally validated engineering instrument. Further testing using real construction site data and established crane planning procedures would be necessary before making stronger claims about its practical reliability. Nevertheless, the current evaluation demonstrates that the framework can produce consistent geometric calculations, display crane interference visually and allow users to examine the relationship between working coverage and clearance. Its procedural environment also provides different urban arrangements without requiring users to model each environment manually. These capabilities establish a useful starting point for further development. For construction managers and crane planners, the practical value of CraneGuard lies in its ability to make potential interference and layout trade-offs easier to examine. The framework provides immediate visual and numerical feedback on crane separation and overlapping working areas. It also allows users to adjust crane positions and observe how these changes affect building coverage and clearance. This is particularly useful during early planning, when several crane arrangements may need to be considered before a detailed lifting plan is prepared. Its browser-based design further reduces the effort required to access and share the tool because it operates through a single HTML file without requiring installation or server access. Colleagues can therefore open the same file in a modern browser and reproduce the same urban environment using the corresponding procedural seed. Although these capabilities do not replace detailed engineering assessments or formal lifting plans, they provide a practical means of exploring crane arrangements and identifying potential problems at an early stage. The study therefore establishes CraneGuard as an interactive screening framework and provides a foundation for further research into geometric and computational approaches to tower crane layout planning in densely built urban environments.

\section{Conclusions}

This study examined whether a procedurally generated three-dimensional urban environment combined with real-time geometric conflict detection can support the exploration of tower crane layouts in densely built cities. CraneGuard, the simulation tool developed for this purpose, was evaluated through functional testing, parameter sensitivity analysis and scenario exploration across ten procedurally generated city layouts. The findings show that CraneGuard provides an effective visual and interactive environment for preliminary assessment of crane arrangements. However, it is not an automated constraint solver or a replacement for formal lifting plans. Functional testing confirmed that the analytical calculations produce consistent and reproducible results. In the default two-crane configuration, the framework reports a minimum clearance of 54.6\,m, which matches the exact Euclidean distance between the crane masts. It also reports an overlap area of 0\,m$^2$, site coverage of 76\% and an OK verdict. The assessment status changes at the specified thresholds, while overlapping crane working areas are displayed through visual markers in the 3D environment. The urban environment is generated using a seeded mulberry32 pseudo-random number generator. All six crane parameters and both building parameters can be adjusted through sliders. This allows the results to be reproduced using a single HTML file in any modern browser without requiring a server, build process or API key. The sensitivity analysis identified horizontal crane geometry as the main influence on the assessment results. Crane position and jib radius determine the conflict status, whereas mast height and jib angle mainly affect the visual representation. The analysis also showed that overlap increases nonlinearly when the working discs intersect, making jib radius an important parameter. However, the two-dimensional calculations can identify interference even where vertical separation between crane components may prevent an actual collision. This conservative approach is useful for preliminary assessment, although it limits the accuracy of the framework when representing real crane operations. The scenario exploration revealed that the assessment results remain unchanged across different procedural city layouts. This occurs because the calculations depend on crane positions, working areas and building parameters rather than the surrounding urban geometry. The generated city therefore serves mainly as a visual aid. It helps planners identify situations where crane masts fall within building footprints or working areas extend across neighbouring structures. However, these surrounding buildings do not directly influence the calculated conflict status. The evaluation also identified three important limitations. First, the 1\,m sampling grid can fail to capture narrow intersections between crane working areas. In the default configuration, the working discs intersect by 5.4\,m, yet the calculated overlap remains 0\,m$^2$ because the intersecting area is narrower than the sampling cells. Second, the OK, TIGHT and CONFLICT assessment thresholds are based on manually defined values. The current assessment logic can also classify a layout as TIGHT even when one of its clearance measurements indicates a serious problem. Third, the overlap calculation treats intersections as continuous conditions, although real tower cranes move during operation and may be scheduled to avoid one another. These limitations provide clear directions for further development. A three-dimensional clearance assessment could account for vertical separation between crane jibs. Testing crane working volumes against surrounding buildings would also allow the urban environment to contribute directly to the conflict calculations. Time-based overlap analysis could consider crane movement schedules and estimate how often conflicts may occur during working hours. The assessment logic could also be improved so that any serious clearance or overlap condition results in a CONFLICT verdict. Further testing against published crane safety standards or experienced practitioners' assessments would help establish more reliable thresholds. This study makes three main contributions. First, it introduces a procedural method for generating urban environments that allows crane layouts to be examined under different building arrangements and urban densities without manually modelling each site. Second, it develops a real-time geometric assessment tool that identifies overlapping crane working areas and presents the results through clear visual indicators. Third, it provides an interactive environment where users can adjust crane positions and operating parameters to compare different layouts while retaining control over the simulation. CraneGuard therefore provides a practical starting point for exploring tower crane arrangements before detailed engineering assessments are undertaken. Its reproducible design and browser-based operation also provide a foundation for further research into computational methods for tower crane layout planning in densely built urban environments.


\end{document}